\documentclass[twocolumn,preprintnumbers,superscriptaddress,aps,nofootinbib]{revtex4-2}
\usepackage{amsmath,amssymb,mathtools}
\usepackage{graphicx}
\usepackage{booktabs,cellspace}
\usepackage{color}
\usepackage{lineno}
\usepackage{caption}
\usepackage{subcaption}
\usepackage{hyperref}
\usepackage{xspace}
\usepackage[normalem]{ulem}
\usepackage{soul}
\usepackage{mathrsfs}
\usepackage{placeins}
\usepackage{float}
\usepackage{tikz-feynman}
\tikzfeynmanset{compat=1.1.0}
\makeatletter 
\renewcommand\onecolumngrid{% <<<<<<
\do@columngrid{one}{\@ne}%
\def\set@footnotewidth{\onecolumngrid}% <<<<<<<<<<<<<<<<
\def\footnoterule{\kern-6pt\hrule width 1.5in\kern6pt}%
}
\makeatother
\usepackage{ragged2e}
\makeatletter
\let\original@makecaption\@makecaption
\def\@makecaption#1#2{%
  \original@makecaption{#1}{\justifying #2\par}%
}
\makeatother
\allowdisplaybreaks

\usepackage{pdfcomment}

\begin{document}

\preprint{CERN-TH-2026-314}

\title{Pseudoscalar quarkonium hadroproduction at next-to-next-to-leading order in QCD}

\author{Alexander~Huss}
\email{alexander.huss@cern.ch}
\affiliation{CERN, Theoretical Physics Department, CH-1211 Geneva 23, Switzerland}
\affiliation{Institut für Theoretische Physik und Astrophysik, Universität Würzburg, Emil-Hilb-Weg 22, 97074 Würzburg, Germany}

\author{Shubhendu~Prasad~Mandal}
\email{shubhendu.mandal@ijclab.in2p3.fr}
\affiliation{Universit\'e Paris-Saclay, CNRS, IJCLab, 91405 Orsay, France}

\author{Matteo~Marcoli}
\email{matteo.marcoli@cern.ch}
\affiliation{CERN, Theoretical Physics Department, CH-1211 Geneva 23, Switzerland}

\author{Melih~A.~Ozcelik}
\email{melih.ozcelik@ijclab.in2p3.fr}
\affiliation{Universit\'e Paris-Saclay, CNRS, IJCLab, 91405 Orsay, France}

\begin{abstract}
In this Letter, we present the first fully differential calculation at next-to-next-to-leading order (NNLO) in quantum chromodynamics (QCD) for the inclusive production of pseudoscalar quarkonium $\eta_Q$ at hadron colliders.
We provide NNLO predictions for differential distributions in rapidity and phase-space-integrated cross sections for the production of charmonium, bottomonium and toponium states in proton--proton collisions at the LHC. In the charmonium and bottomonium cases, we observe sizeable NNLO corrections, while for toponium production, due to its higher mass scale, we find excellent perturbative convergence across a broad range of collider energies. 
\end{abstract}

\maketitle

\paragraph*{Introduction ---}

With the advent of the high-luminosity phase at the Large Hadron Collider (HL-LHC), the upcoming Electron-Ion Collider (EIC), and the proposed Future Circular Collider (FCC), it becomes crucial to improve the theoretical predictions for a large number of observables in order to match the improved accuracy on the experimental side.

Within this precision program, the physics of quarkonia is quite interesting, as their study allows us to investigate both the perturbative and the non-perturbative regimes of quantum chromodynamics (QCD) \cite{Kramer:2001hh, Lansberg:2019adr, QuarkoniumWorkingGroup:2004kpm, Lansberg:2006dh, Andronic:2015wma}. Quarkonia are bound states consisting of a heavy quark and its anti-quark, $Q\bar{Q}$, and are the QCD analog of the positronium bound states in quantum electrodynamics. Charm ($Q=c$) and bottom quarks ($Q=b$) form charmonium and bottomonium states respectively. Top quarks ($Q=t$) would form toponium bound states, which have not been directly observed yet. However, this has emerged as a topic of considerable attention due to recent measurements of $t\bar{t}$ production close to threshold by the ATLAS and CMS experiments at the LHC~\cite{ATLAS:2023fsd,CMS:2024pts,CMS:2025kzt,ATLAS:2026dbe}.

Charmonium and bottomonium production at hadron colliders provide valuable probes of the gluon content of the proton at low energy scales, of the order of the charm- and bottom-quark masses, where parton distribution functions (PDFs) remain poorly constrained. Their study can therefore improve our understanding of the proton's partonic structure in this regime~\cite{Halzen:1984rq, Martin:1987ww, Martin:1987vw, Jung:1992uj, Lansberg:2020ejc}. Similar applications exist for generalized parton distributions (GPDs) and transverse-momentum dependent (TMD) factorization \cite{Ryskin:1995hz, Scarpa:2019fol}. For prospects in quarkonium physics at the HL-LHC, the EIC and the FCC, we guide the reader to refs.~\cite{Chapon:2020heu, Boer:2024ylx, He:2019tig}.

In this Letter, we focus on the $\eta_Q$ meson, which is the pseudoscalar particle corresponding to the ground state in quarkonium spectroscopies. The Leading Order (LO) contribution for the cross section of $\eta_Q$ hadroproduction proceeds via the fusion of two gluons, $gg \rightarrow \eta_Q$. The first next-to-leading order (NLO) calculation in QCD for a hypothetical toponium bound state dates back to the 1990s~\cite{Kuhn:1992qw}, before the discovery of the top quark at the Tevatron. This NLO calculation was subsequently reproduced in refs.~\cite{Schuler:1994hy,Petrelli:1997ge}, with the first phenomenological application for the charmonium case $\eta_c$ in ref.~\cite{Schuler:1994hy}.

At low scales of the order of the charm-quark mass $m_c$, the strong coupling constant can be relatively large with $\alpha_s{(m_c)}\approx 0.3$. Hence, QCD corrections can be particularly enhanced for the charmonium case. It has been observed already in the 1990s, see refs.~\cite{Schuler:1994hy,Mangano:1996kg}, that NLO corrections for charmonium hadroproduction can exhibit unphysical cross section behaviours at rather large collision energies $\sqrt{s}$ and for certain values of the factorization and renormalization scales. In ref.~\cite{Lansberg:2020ejc}, we have addressed how this instability can be prevented by a suitable choice of the factorization scale that yields stable NLO cross section results. Alternative approaches include resummation effects of high-energy logarithms in ref.~\cite{Lansberg:2021vie}. Related analyses were performed for $J/\psi$ photoproduction in refs.~\cite{ColpaniSerri:2021bla,Lansberg:2023kzf}.

In order to provide reliable cross section predictions for inclusive quarkonium hadroproduction, it is therefore indispensable to include next-to-next-to-leading order (NNLO) QCD corrections in the phenomenological analysis. Their size can be significant and their inclusion can reduce the large scale uncertainties observed at NLO. There exists currently no NNLO QCD computation for inclusive quarkonium hadroproduction, these have only been documented for some exclusive production processes in electron--positron collisions and some decay processes \cite{Feng:2015uha,Sang:2015uxg,Feng:2017hlu,Feng:2019zmt,Sang:2020fql,Sang:2022kub,Huang:2023pmn,Huang:2022dfw,Chen:2026maw,Chang:2026vqf,Zeng:2026ois}.\footnote{While our paper was being finalized, a related work discussing NNLO corrections to the integrated cross section for toponium production at the LHC was presented~\cite{Klein:2026uoj}. We compare our results with the ones reported in~\cite{Klein:2026uoj} in the supplemental material~\cite{supplemental}, finding very good agreement.}

We present here for the first time in the literature fully differential NNLO QCD predictions for the production of an $\eta_Q$ meson at hadron colliders.
In the following we will first outline the setup of the NNLO calculation before discussing the phenomenological results, and closing with our conclusions and outlook.

\paragraph*{Setup of the Calculation ---}

Within collinear factorization, the differential cross section for the inclusive production of a heavy quarkonium state, denoted with $\mathcal{Q}$, at hadron colliders can be expressed as the convolution of two parton distribution functions with the partonic cross section as
\begin{equation}
\begin{split}
    d\sigma_{AB} = \sum_{ab} \int dx_1\, dx_2\, f_{a/A}{(x_1)}\, f_{b/B}{(x_2)}\, d\hat\sigma_{ab}{(\mathcal{Q}+X)}\,,
\end{split}
\end{equation}
where $f_{a/A}{(x_1)}$ indicates the PDF of parton $a$ in the colliding hadron $A$ carrying momentum fraction $x_1$, and the sum extends over the different partonic channels $ab$. Within the framework of non-relativistic QCD (NRQCD) \cite{Bodwin:1994jh}, the partonic cross section, $d\hat\sigma_{ab}$, can be further factorized as
\begin{equation}
    d\hat\sigma_{ab}{(\mathcal{Q}+X)} = d\hat\sigma_{ab}{(Q\bar{Q}[n]+X)} \langle \mathcal{O}^n_{\mathcal{Q}} \rangle\,,
\end{equation}
where $d\hat\sigma_{ab}{(Q\bar{Q}[n]+X)}$ is the perturbative short-distance coefficient that describes the production of a heavy-quark pair $Q\bar{Q}$ in a specific spin- and colour-configuration $n$, and $\langle \mathcal{O}^n_{\mathcal{Q}} \rangle$ is the non-perturbative long-distance matrix element (LDME), which encodes the hadronization of the $Q\bar{Q}[n]$ pair into the $\mathcal{Q}$ state.

\begin{figure*}[t]
    \begin{subfigure}{\columnwidth}
    \includegraphics[width = \textwidth]{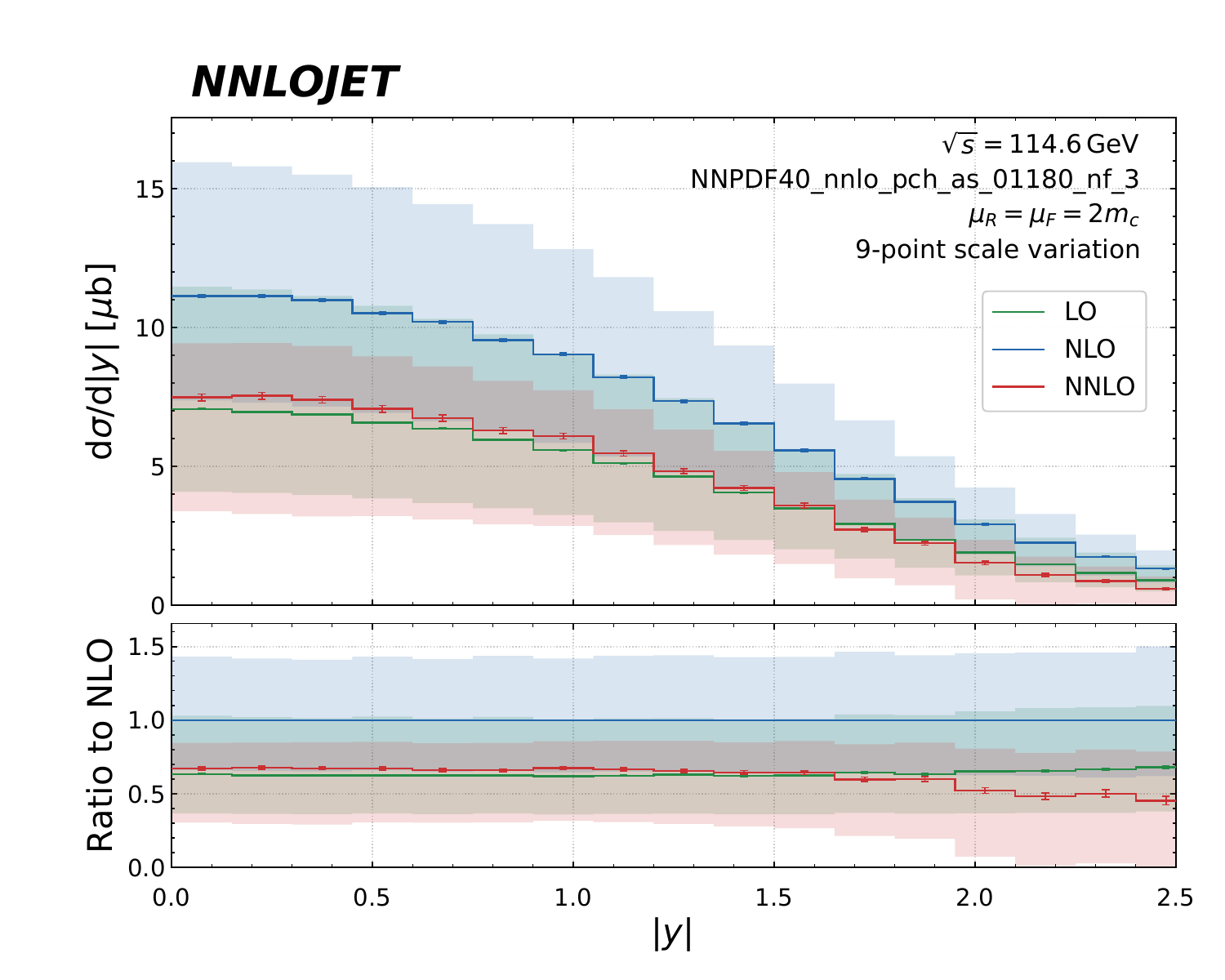}
    \end{subfigure}
    \begin{subfigure}{\columnwidth}
    \includegraphics[width = \textwidth]{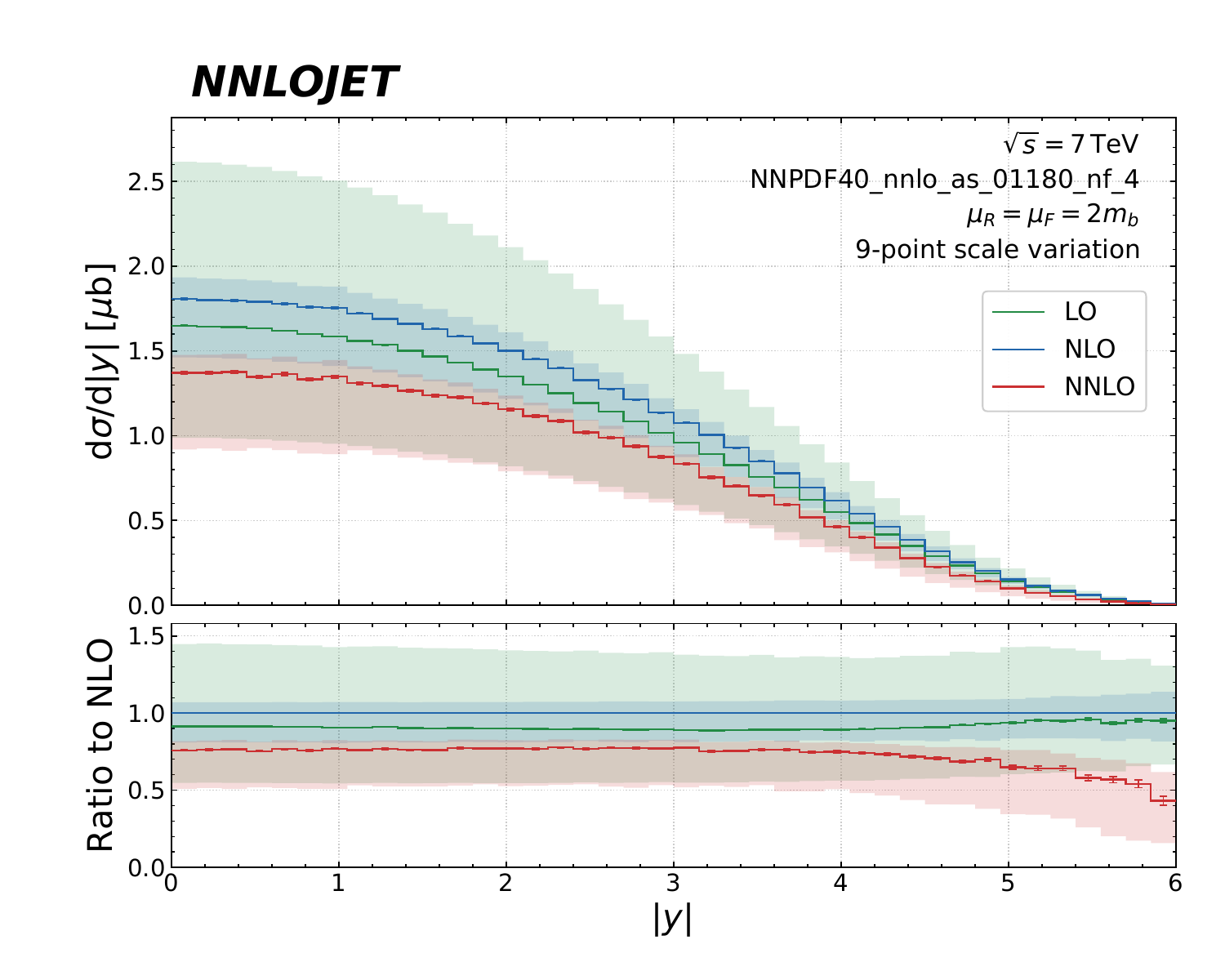}
    \end{subfigure}
  \caption{
  Absolute rapidity distributions for $\eta_c$ production at $\sqrt{s}=114.6\text{ GeV}$ (left plot) and $\eta_b$ production at $\sqrt{s}=7\text{ TeV}$ (right plot) at LO (green), NLO (blue) and NNLO (red) in QCD. The shaded bands indicate the 9-point scale variation envelope (see text for details). The ratio to the NLO predictions is shown in the lower panel.}
  \label{fig:etacetab}
\end{figure*}

In this work, we focus on the pseudoscalar quarkonium state $\eta_Q$ which is predominantly produced in the specific configuration $n={^1S_0^{[1]}}$. Here, we have made use of the spectroscopic notation $^{2S+1}L_J$, where $S=0$ indicates the overall spin of the $Q\bar{Q}$ pair, $L=0$ is its orbital angular momentum, thereby indicating an $S$-wave state, and $J=0$ is the total angular momentum of the $Q\bar{Q}$ pair. The superscript $[1]$ indicates that the quarkonium is in a colour-singlet state. The mass of the bound state is taken to be twice the mass of the heavy quark, $M_{\mathcal{Q}}=2m_Q$.

At leading order in the relativistic velocity parameter $v^2$, the LDME for $\eta_Q$ can be expressed in terms of the radial wave-function at the origin as follows
\begin{equation}
   \langle \mathcal{O}^{^1S_0^{[1]}}_{\eta_Q} \rangle = \frac{2N_c \left(2J+1\right)}{4\pi}\, |R_0|^2 \,,
\end{equation}
where above we set $J=0$ for the $\eta_Q$ case, and $N_c=3$ is the rank of the $SU(N_c)$ Lie group. Due to the heavy-quark spin symmetry, the value of $|R_0|^2$ is the same for both the spin-triplet particles, $J/\psi$ ($c\bar{c}$) and $\Upsilon$ ($b\bar{b}$), which are produced predominantly in the $^3S_1$ state, and the $\eta_Q$ state up to corrections at higher orders in $v^2$.

We compute the hadronic cross section up to NNLO in QCD. It can be expressed as a series expansion in the strong coupling constant $\alpha_s$
where the cross section at the $n$-th order labelled $\text{N}^n{\rm LO}$ reads
\begin{align}
    d\sigma_{\text{N}^n{\rm LO}} = \left(\frac{\alpha_s}{\pi}\right)^{2} \sum_{i=0}^n \left(\frac{\alpha_s}{\pi}\right)^{i} d\sigma_{AB}^{(i)}\,.
\end{align}

While the LO contributions consists only of the trivial tree-level process $gg \rightarrow \eta_Q$, the higher-order corrections entail both real-emission contributions, where additional partons are emitted in the final state, and virtual contributions that involve loop corrections. At NNLO, one has to include contributions with up to
two additional final-state partons at tree level, one at one loop, and none at two loops.

To compute these amplitudes, we first generate all relevant Feynman diagrams for the production of a $Q\bar{Q}$ pair at threshold. We then apply the spin and colour projection operators to project the heavy-quark pair onto the $^1S_0^{[1]}$ state \cite{Bodwin:1994jh}. The Dirac and colour algebra, as well as the analytic simplifications, are performed with dedicated tools~\cite{Hahn:2000kx,Shtabovenko:2016sxi,Shtabovenko:2020gxv,Shtabovenko:2023idz,Heller:2021qkz,Feng:2012iq,Smirnov:2019qkx,Smirnov:2023yhb}.

For the virtual amplitudes, the Feynman loop integrals are reduced to so-called master integrals via integration-by-parts (IBP) identities \cite{Chetyrkin:1981qh, Chetyrkin:1979bj}. At one-loop, the master integrals can be expressed analytically in terms of multiple polylogarithms (MPLs)~\cite{Goncharov:2001iea}, while at higher loop orders one encounters more complex mathematical structures, including elliptic multiple polylogarithms (eMPLs)~\cite{Brown:2011wfj,Broedel:2014vla,Broedel:2017kkb}. We validated our analytic expressions of one-loop integrals numerically against the $\texttt{pySecDec}$ package~\cite{Borowka:2017idc} and found excellent agreement across the entirety of the phase space. The two-loop master integrals were computed by one of us in refs.~\cite{Abreu:2022cco, Abreu:2022vei} fully analytically in terms of MPLs, eMPLs and their subset of iterated integrals of Eisenstein series, as well as in a high-precision numerical form, which is what is implemented in the context of this work. We refer to refs.~\cite{Abreu:2022cco, Abreu:2022vei} for further details on the computational steps. We note that we included in our calculation virtual corrections associated with the insertion of a heavy-quark loop of the same flavour as the heavy quark forming the bound state. The renormalization of loop amplitudes is however performed with only $n_l$ light-quark flavours in the running of $\alpha_s$. 

Beyond LO, QCD scattering amplitudes exhibit so-called infrared singularities. Real-emission corrections develop a divergent behaviour when on-shell external particles approach soft and/or collinear limits, while virtual corrections, even after renormalization, include explicit singularities arising from the loop-momentum integration. The Kinoshita--Lee--Nauenberg theorem~\cite{Kinoshita:1962ur,Lee:1964is} guarantees that for sufficiently inclusive observables such singularities cancel exactly between real and virtual corrections at each order in perturbation theory. However, dedicated frameworks are required to regularize the divergences across phase spaces of different multiplicities and achieve their complete cancellation.

In this paper, we make use of the antenna subtraction scheme~\cite{Gehrmann-DeRidder:2005btv,Daleo:2006xa,Currie:2013vh} which allows to perform NNLO calculations for a wide range of processes. It is implemented in the \texttt{NNLOJET} parton-level Monte Carlo event generator~\cite{NNLOJET:2025rno}, which has been suitably extended in the context of this work to include the necessary scattering amplitudes for $\eta_Q$ hadroproduction up to NNLO.

Specific to quarkonium physics, in addition to the standard QCD infrared divergences, the two-loop amplitudes exhibit singularities related to the bound state. As is customary, within the NRQCD framework, these are subtracted and absorbed into the quarkonium LDME in the $\overline{\text{MS}}$-scheme~\cite{Czarnecki:2001zc,Feng:2015uha,Feng:2017hlu}. In particular, this introduces the NRQCD scale $\mu_{\Lambda}$ at the level of the partonic cross section.

Our implementation has been validated at NLO against the results of ref.~\cite{Lansberg:2020ejc}, finding perfect agreement. At NNLO, we have verified that the infrared singularities are completely removed within the antenna subtraction method, both at the level of real corrections, where the cancellations between matrix elements and dedicated infrared counterterms have been checked at high numerical precision, and for virtual corrections, where the cancellation of infrared poles has been established analytically.

\begin{figure*}[t]
    \begin{subfigure}{\columnwidth}
   \includegraphics[width = \textwidth]{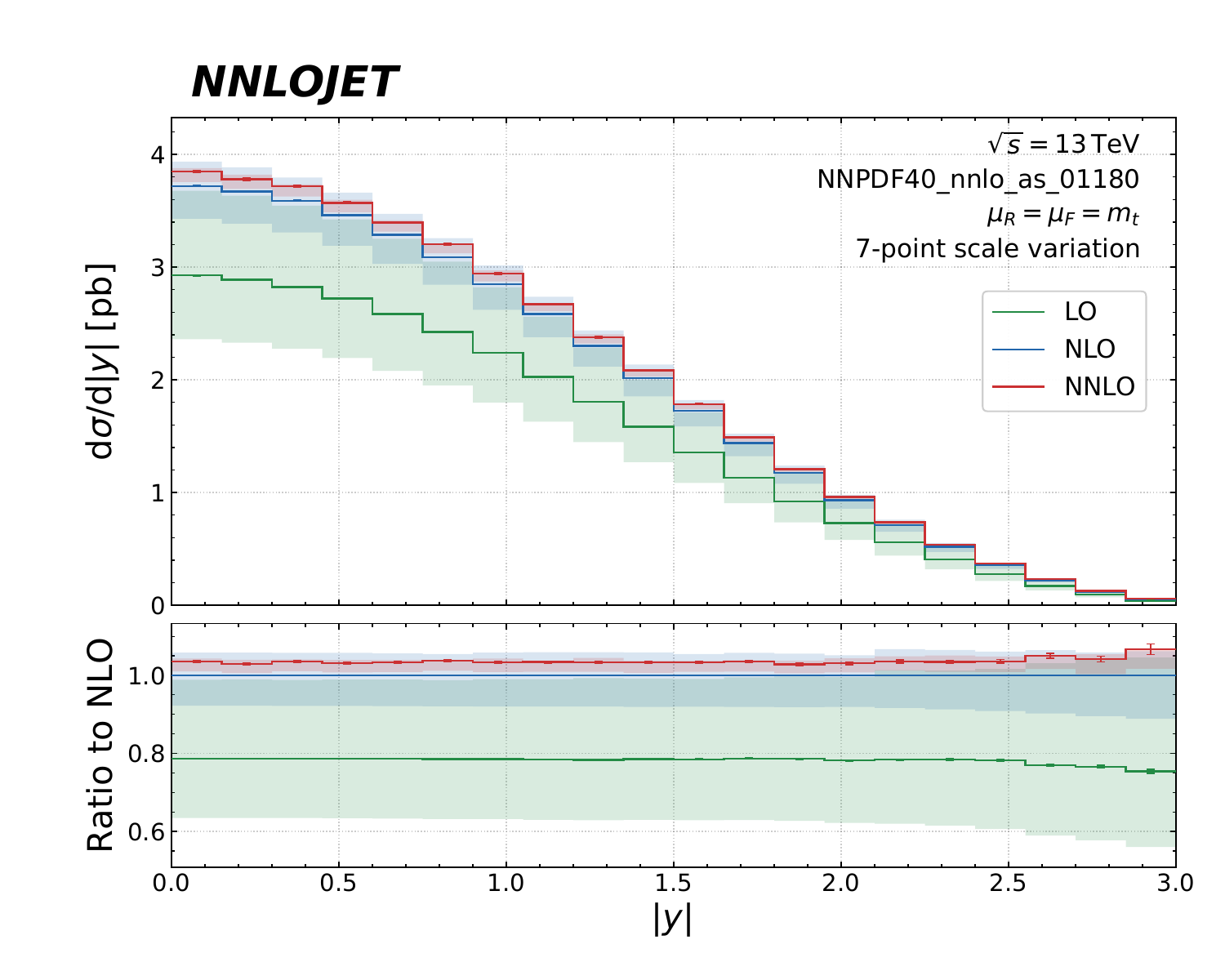}
    \end{subfigure}
    \begin{subfigure}{\columnwidth}
    \includegraphics[width = \textwidth]{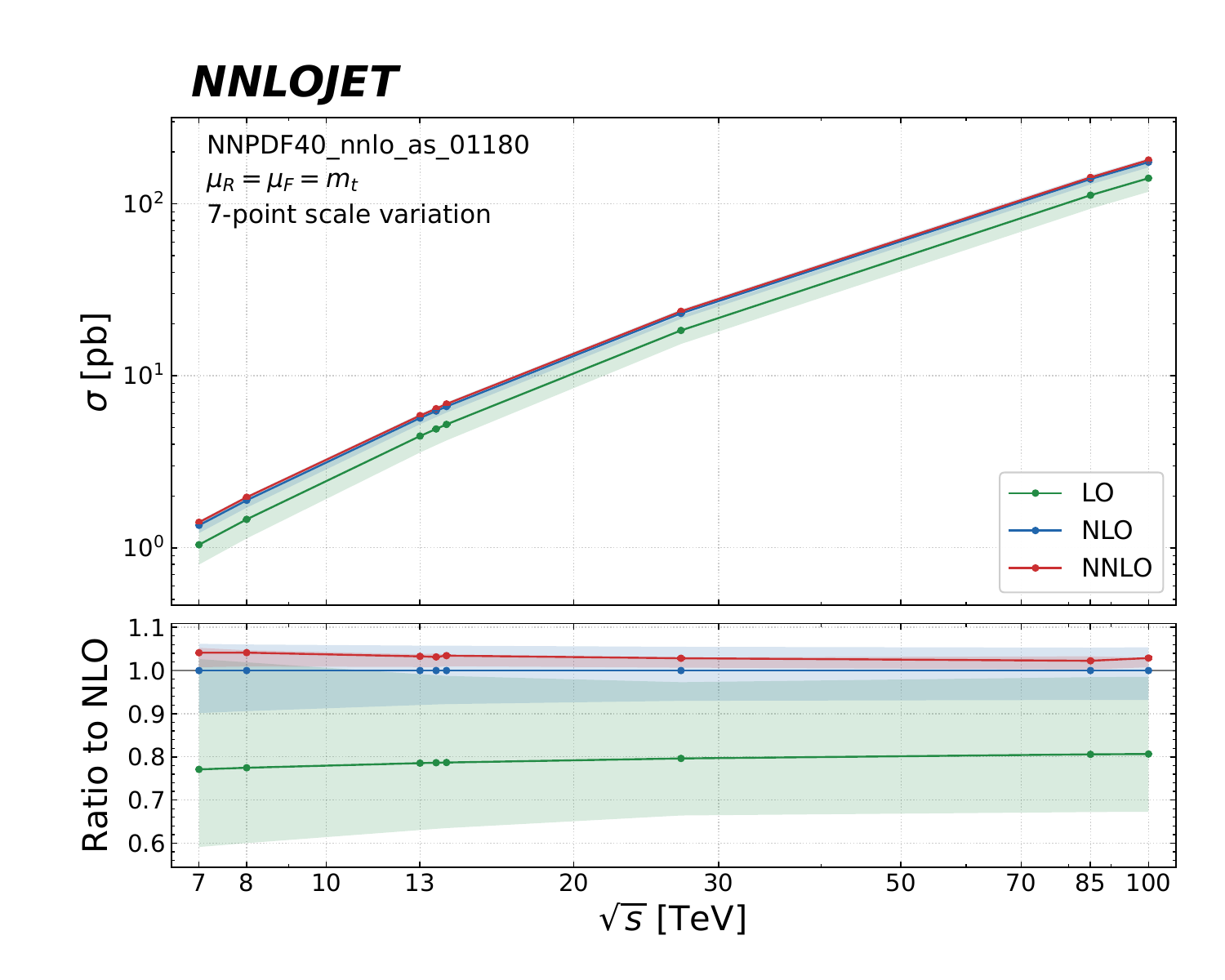}
    \end{subfigure}
  \caption{
  Toponium production: absolute rapidity distributions at $\sqrt{s}=13\text{ TeV}$ (left plot) and integrated cross section $\sigma$ as a function of the collider energy (right plot) at LO (green), NLO (blue) and NNLO (red) in QCD. The shaded bands indicate the 7-point scale variation envelope (see text for details). The ratio to the NLO predictions is shown in the lower panel.}
  \label{fig:etat}
\end{figure*}

\paragraph*{Phenomenological results ---}

In this section, we present for the first time in the literature the NNLO QCD corrections for charmonium and bottomonium production at hadron colliders. As a further outcome of our implementation, we are also in a position to report the first NNLO QCD corrections to the differential rapidity distribution of the pseudoscalar toponium state.

Similarly as was done in ref.~\cite{Lansberg:2020ejc}, we compute the rapidity distributions for $\eta_c$ production at $\sqrt{s}=114.6$~GeV, corresponding to the center-of-mass energy of fixed-target experiments at the LHC~\cite{Chapon:2020heu}. For the $\eta_b$ case, we consider the production at the LHC energy of $\sqrt{s}=7$~TeV in collider mode. For the toponium case, motivated by the existing threshold enhancements reported by ATLAS and CMS relative to their respective baseline predictions, we calculate the production at $\sqrt{s}=13$ TeV. We also compute the integrated cross section for toponium production at different energies ranging from LHC energies at $\sqrt{s}=7\text{ TeV}$ up to FCC energies of $\sqrt{s}=100\text{ TeV}$.

We adopt the following values for the heavy-quark mass, $m_Q$, and the number of active light-quark flavours, $n_l^Q$,
\begin{align}
    &m_c = 1.5\text{ GeV}\,, \quad m_b = 4.75\text{ GeV}\,, \quad m_t = 172.6\text{ GeV}\,, \nonumber
    \\    
    &\hspace{0.1cm} n_l^c = 3\,, \hspace{1.55cm} n_l^b = 4\,, \hspace{1.7cm} n_l^{t} = 5\,.
\end{align}

In order to be consistent with the flavour scheme used in the perturbative short-distance contribution, we employ the \texttt{NNPDF40\_nnlo\_pch\_as\_01180\_nf\_3} PDF set for the $\eta_c$ case, the \texttt{NNPDF40\_nnlo\_as\_01180\_nf\_4} set for $\eta_b$, and the \texttt{NNPDF40\_nnlo\_as\_01180} for $\eta_t$, which have been obtained from a global NNLO fit within the 3-flavour, the 4-flavour and the 5-flavour schemes respectively~\cite{NNPDF:2021njg}. The PDFs and the running of the strong coupling are evaluated through the \texttt{LHAPDF} interface~\cite{Buckley:2014ana}. We make use of the central PDF set here only, and will postpone a more detailed discussion, similar to the study in ref.~\cite{Lansberg:2020ejc}, on the PDF uncertainties and the impact of the different NNLO PDF parametrizations on quarkonium hadroproduction in a follow-up paper.

For the renormalization scale $\mu_R$ and the factorization scale $\mu_F$, in the charmonium and bottomonium cases we consider the central scale choice to be $\mu_R^2=\mu_F^2=4m_Q^2$, which corresponds to the mass squared of the quarkonium. In order to estimate the theoretical uncertainties from the missing higher-order QCD corrections, we vary both $\mu_R^2$ and $\mu_F^2$ individually by a factor of two for the charmonium and the bottomonium cases as is done in other quarkonium physics calculations~\cite{Feng:2015uha,Feng:2017hlu,Babiarz:2025agk}. This leads to 9-point scale variation uncertainties. On the other hand, for toponium, similarly to what is done in open $t\bar{t}$ production calculations~\cite{Czakon:2013goa}, we choose as central scale $\mu_R^2=\mu_F^2=m_t^2$, and employ the conventional 7-point variation, where we vary $\mu_R^2$ and $\mu_F^2$ individually by a factor of four instead, under the constraint $1/4 \leq \mu_R^2 /\mu_F^2\leq 4$.

\begin{table*}[t]
\centering
\begingroup
\setlength{\tabcolsep}{5pt}
\renewcommand{\arraystretch}{1.4}
\begin{tabular}{llccc}
\toprule
State & $\sqrt{s}$ & $\sigma_{\rm LO}$ & $\sigma_{\rm NLO}$ & $\sigma_{\rm NNLO}$ \\
\midrule
$\eta_c$ & $114.6\,\mathrm{GeV}$
& $11.26^{+62\%}_{-42\%}$ $\mu$b
& $17.91^{+43\%}_{-35\%}$ $\mu$b
& $11.57(5)^{+31\%}_{-57\%}$ $\mu$b\\
$\eta_b$ & $7\,\mathrm{TeV}$
& $5.448^{+56\%}_{-39\%}$ $\mu$b
& $6.033^{+7.4\%}_{-19\%}$ $\mu$b
& $4.589(5)^{+7.7\%}_{-32\%}$  $\mu$b\\
$\eta_t$ & $13\,\mathrm{TeV}$
& $4.459^{+26\%}_{-20\%}$ pb
& $5.676^{+5.8\%}_{-8.0\%}$ pb
& $5.867(4)^{+0.63\%}_{-2.4\%}$ pb \\
\bottomrule
\end{tabular}
\endgroup
\caption{Inclusive quarkonium production cross sections at LO, NLO and NNLO. The upper and lower scale
variations are given as percentages of the central-scale predictions (see text for details). Numbers in parentheses indicate the numerical uncertainty.}
\label{tab:quarkonium-cross-sections}
\end{table*}

As mentioned before, in addition to these two scales, both the two-loop amplitudes and the LDME exhibit a dependence on the non-perturbative NRQCD scale $\mu_{\Lambda}$. In this work, similarly to what was done in ref.~\cite{Babiarz:2025agk}, we choose the NRQCD scale to be equal to the typical relative momentum of the heavy quark in the rest frame of the $Q\bar{Q}$ pair, hence set $\mu_{\Lambda}^2 = m_Q^2 v^2$.

The values of the non-perturbative radial wavefunction $|R_0|^2$ and the velocity parameter $v^2$ for the charmonium and bottomonium states can be extracted from potential-model calculations, see for instance ref.~\cite{Bodwin:2007fz}. For the $\eta_c$ and the $\eta_b$ cases, we use the same $|R_0|^2$ values as in ref.~\cite{Lansberg:2020ejc}. For the toponium case, the radial wavefunction can be expressed perturbatively as an expansion in the strong coupling constant \cite{Melnikov:1998ug,Penin:1998kx,Beneke:1999qg,Penin:2004ay,Beneke:2005hg}. We note that we include the contributions from all radial excitations ($1S$, $2S$, ...). In order to compute $|R_0|^2$, we expand the expression throughout NNLO in $\alpha_s$ and we set the NRQCD scale $\mu_{\Lambda}$ to the same value as in the short-distance contribution. For the value of the $v^2$ in toponium, we extract it from the typical momentum, $m_t v= 20\text{ GeV}$, computed in ref.~\cite{Fuks:2024yjj}. This leads to the following values
\begin{align}
    |R_0|_{\eta_c}^2 &= 1 \text{ GeV}^3\,, \qquad\quad\;\;\,  v_{\eta_c}^2=0.2 \,,
    \nonumber
    \\
    |R_0|_{\eta_b}^2 &= 7.5\text{ GeV}^3\,, \qquad\quad  v_{\eta_b}^2=0.1 \,,
    \\
    |R_0|_{\eta_t}^2 &= 33742.4\text{ GeV}^3\,, \quad  v_{\eta_t}^2=0.0134 \,.
    \nonumber
\end{align}

In Fig.~\ref{fig:etacetab} we display the rapidity distributions for $\eta_c$ (left plot) and $\eta_b$ (right plot). For the charmonium case, we observe that, while the NLO corrections are positive and increase the LO cross section by $60\%$, the NNLO corrections are sizeable and negative. They correspond to a $35$\% decrease and push the distribution closer to the original LO result, effectively canceling the NLO corrections. The uncertainty bands of the LO, NLO and NNLO curves all overlap and we observe a marginal decrease in size from NLO to NNLO. For the bottomonium case (right plot), the NLO corrections are again positive across different rapidities with corrections of around $10\%$ on the LO, while the negative NNLO corrections, which amount to around $25\%$ of the NLO, push the distribution this time below the LO results. The size of the theory uncertainty bands significantly decreases from LO to NLO, but no further reduction is observed from NLO to NNLO.

We note that for both charmonium and bottomonium production at the energies considered, we observe partial cancellations between the dominant partonic channels at NLO. In particular, the $qg(\bar{q}g)$-induced contribution is negative and compensates the positive correction stemming from the $gg$-induced one. Such cancellation is not present at NNLO, where both channels provide a negative correction. This suggests that the NLO corrections and the related theory uncertainties are accidentally small. A similar behaviour was observed in the Drell--Yan process at NNLO and next-to-next-to-next-to-leading order (N$^3$LO)~\cite{Duhr:2020seh,Chen:2021vtu,Baglio:2022wzu}. In particular, large cancellations between partonic channels are present at NNLO~\cite{Cruz-Martinez:2025ffa}. Hence, N$^3$LO corrections appear to be particularly large and lie outside the NNLO uncertainty bands. We leave a more detailed investigation on this for future work.

For toponium production, we present in Fig.~\ref{fig:etat} the rapidity distribution at $\sqrt{s}=13\text{ TeV}$ (left plot), and the total production cross section as a function of the collider energy from $\sqrt{s}=7\text{ TeV}$ up to $\sqrt{s}=100 \text{ TeV}$ (right plot). At $13$ TeV, we find that the NLO corrections increase the central LO rapidity distribution curves by a flat factor of $27\%$, and NNLO corrections lead to a further flat increase of $3.5\%$. We observe very good perturbative convergence, with higher-order predictions lying within the lower-order uncertainties. The relative size of the theory uncertainty bands compared to the corresponding central-scale predictions reduce significantly from around $30\%$ at LO, to $10\%$ at NLO, and to just $3\%$ at NNLO. At the level of the integrated cross section, the features observed at $13 \text{ TeV}$ hold across all the considered collider energies.

In Tab.~\ref{tab:quarkonium-cross-sections}, we report the values of the total cross sections for charmonium, bottomonium and toponium production. As expected from the flat behaviour of the corrections in the rapidity distributions, the perturbative convergence of the phase-space-integrated cross section follows the one observed at the differential level. We note that our prediction for toponium production at $\sqrt{s}=13\text{ TeV}$, $\sigma_{\rm NNLO} = 5.867^{+0.63\%}_{-2.4\%} \text{ pb}$, is relevant for the debate concerning the excess observed by the ATLAS and CMS experiments for $t\bar{t}$ production at threshold ($\sigma_{\rm ATLAS} = 9.3^{+1.4}_{-1.3} \text{ pb}$, and $\sigma_{\rm CMS} = 8.8^{+1.2}_{-1.4} \text{ pb}$). 
To obtain reliable phenomenological predictions, in addition to this bound-state contribution~\cite{Fuks:2021xje,Fuks:2024yjj,Fuks:2025wtq,Garzelli:2024uhe}, resummation and threshold effects must be taken into account, as discussed in ref.~\cite{Beneke:2011mq,Nason:2025hix,Nason:2026oka}. We leave to future work the investigation of the impact that the NNLO corrections computed in this work may have in the explanation of the excess.

\paragraph*{Conclusions and Outlook ---}

In this Letter, we presented the first fully differential calculation at NNLO in QCD for pseudoscalar quarkonium production at hadron colliders. This comes more than 30 years after the first NLO corrections appeared in the 1990s.

We investigated the rapidity distributions for $\eta_c$ production at $\sqrt{s}=114.6 \text{ GeV}$, relevant for the fixed-target experiments at the LHC, and for $\eta_b$ production at $\sqrt{s}=7 \text{ TeV}$. At NNLO, we found sizeable negative corrections with little, if any, reduction in theory uncertainties, estimated via the variation of perturbative scales.

Given the strong dependence of NLO predictions for charmonium production on the PDF parametrization~\cite{Lansberg:2020ejc}, we will explore in more detail the sensitivity of the NNLO corrections to different choices of PDF sets in a follow-up paper. In the context of this future study, we will also focus on $\eta_c$ and $\eta_b$ hadroproduction at larger collision energies, and investigate the dependence of the NNLO cross sections on different renormalization and factorization scale settings.

We also studied the production of a toponium bound state $\eta_t$. We provided differential distributions in rapidity at $\sqrt{s}=13 \text{ TeV}$, as well as the energy evolution of the phase-space-integrated cross section from LHC energies up to FCC ones. In this case, NNLO corrections are positive and very good perturbative convergence is observed across the considered energy window. We leave the implications for the threshold enhancement to future work.

\begin{acknowledgments}

This research was supported by the IDEX Paris-Saclay France 2030 program (P2I - Graduate School Physique) under grant ANR-11-IDEX-0003.

\end{acknowledgments}

\bibliography{references.bib}

\newpage

\onecolumngrid
\newpage
\appendix

\setcounter{figure}{0}
\renewcommand{\thefigure}{A\arabic{figure}}
\makeatother

\setcounter{table}{0}
\renewcommand{\thetable}{A\arabic{table}}
\makeatother

\section{Supplementary material}

Here we compare the results obtained in this work for the higher-order corrections to the short-distance contribution to the integrated cross section for toponium production against the ones presented in ref.~\cite{Klein:2026uoj}, that appeared while our publication was under finalization. To compare with ref.~\cite{Klein:2026uoj}, we converted our results to the soft-improved matching (SIM) scheme of ref.~\cite{Maxia:2026fbz}. This effectively amounts to setting
\begin{equation}
    |R_0|_{\eta_t}^2 = 30101.7\text{ GeV}^3\,, \qquad v_{\eta_t}^2=0.0405231\,.
\end{equation}

We report the comparison in Table~\ref{tab:toponium-validation}. We find very good agreement for both the NLO and NNLO corrections across all the considered collider energies. We note that ref.~\cite{Klein:2026uoj} does not provide error estimates for the quoted numbers.

\begin{table*}[t]
\centering
\begingroup
\setlength{\tabcolsep}{3pt}
\renewcommand{\arraystretch}{1.2}
\begin{tabular}{l*{8}{r}}
\toprule
$\sqrt{s}$ [TeV] & $7$ & $8$ & $13$ & $13.6$ & $14$ & $27$ & $85$ & $100$ \\
\hline
$\Delta_{\mathrm{NLO}}/\sigma_{\mathrm{LO}}$ [\%] & $29.7$ & $29.1$ & $27.3$ & $27.2$ & $27.1$ & $25.5$ & $24.1$ & $24.0$ \\
$\Delta_{\mathrm{NLO}}/\sigma_{\mathrm{LO}}$ [\%]~\cite{Klein:2026uoj} & $29.7$ & $29.1$ & $27.3$ & $27.2$ & $27.1$ & $25.5$ & $24.1$ & $24.0$ \\
\hline
$\Delta_{\mathrm{NNLO}}/\sigma_{\mathrm{LO}}$ [\%] & $0.55(6)$ & $0.14(9)$ & $-0.58(7)$ & $-0.65(7)$ & $-0.63(7)$ & $-1.2(1)$ & $-2.1(2)$ & $-1.9(2)$ \\
$\Delta_{\mathrm{NNLO}}/\sigma_{\mathrm{LO}}$ [\%]~\cite{Klein:2026uoj} & $0.4$ & $0.2$ & $-0.6$ & $-0.7$ & $-0.7$ & $-1.4$ & $-2.1$ & $-2.1$ \\
\bottomrule
\end{tabular}%
\endgroup
\caption{Higher-order corrections to the short-distance cross section for toponium production as percentages of the LO cross section at $\mu_R=\mu_F=m_t=172.6\,\mathrm{GeV}$, for various collider energies. At each order, we compare the results obtained in this work with the ones reported in ref.~\cite{Klein:2026uoj}. $\Delta_{\mathrm{NLO}}=\sigma_{\mathrm{NLO}}-\sigma_{\mathrm{LO}}$ and $\Delta_{\mathrm{NNLO}}=\sigma_{\mathrm{NNLO}}-\sigma_{\mathrm{NLO}}$. Numbers in parentheses indicate the numerical uncertainty.}
\label{tab:toponium-validation}
\end{table*}

\end{document}